\documentclass[aps,prl,preprint,superscriptaddress]{revtex4-2}

\usepackage[T1]{fontenc}
\usepackage{amsmath}
\usepackage{graphicx}

\makeatletter

\usepackage{times}
\makeatother

\usepackage{babel}

\begin{document}
\global\long\def\cb{\boldsymbol{c}}%
\global\long\def\sb{\boldsymbol{\sigma}}%
\global\long\def\ub{\boldsymbol{u}}%
\global\long\def\gradu{\nabla\ub}%
\global\long\def\db{\boldsymbol{\delta}}%
\global\long\def\kb{\boldsymbol{k}}%
\global\long\def\wi{\text{Wi}}%

\title{A Subcritical Flow Instability in Planar Extension of Polymer Melts}

\author{Charles T. Drucker}
\email{c.drucker@ucla.edu}
\affiliation{Department of Chemical and Biomolecular Engineering,
University of California, Los Angeles,
Los Angeles, California 90095, United States}

\author{Oceana Alessandro}
\email{oceaxa@g.ucla.edu}
\affiliation{Department of Chemical and Biomolecular Engineering,
University of California, Los Angeles,
Los Angeles, California 90095, United States}

\author{Joseph D. Peterson}
\email{jdp3@g.ucla.edu}
\affiliation{Department of Chemical and Biomolecular Engineering,
University of California, Los Angeles,
Los Angeles, California 90095, United States}

\begin{abstract}
We present predictions for 2D planar extensional flows of monodisperse entangled polymer melts based on calculations of the Rolie-Poly model.  Linear asymptotic stability is guaranteed in all cases, but transient amplification of small perturbations can be significant.  For sufficiently large perturbations in fast and entangled flows, nonlinear interactions trigger a subcritical instability.  The unstable flow achieves planar extension via shearing in alternating directions along disordered microscopic (stress diffusion length) slip planes that are transiently created and destroyed by the flow.

\end{abstract}

\maketitle

\section{Introduction and Background}\label{sec:Introduction}

Flow instabilities are typically studied at the level of a continuum fluid, and heterogeneity at molecular scales is assumed to be random, uncorrelated, and accounted for via closure approximations. In some cases, however, flow can induce microscopic spatially correlated heterogeneity, fundamentally changing the nature of the material. Shear induced demixing (SID) instabilities are a well established example \cite{saito2003phase,fielding2003early}, since phase separated materials have very different flow behavior from well mixed systems. While SID is now well understood, other examples of microscopic flow-induced heterogeneity remain as open questions and active areas of research. 

In a recent study by Sefiddashti, Edwards, and Khomami \cite{nafar2018configurational}, detailed non-equilibrium molecular dynamics (NEMD) simulations of highly entangled monodisperse linear polymers in steady planar extensional flow revealed a ``configurational microphase separation'' (CMS). In the simulations, highly stretched polymers spontaneously segregated in flow to form a  persistent cross-hatch pattern in the plane of flow on lengthscales comparable to the size of a polymer coil. These predictions were surprising and even controversial for two reasons. First, in planar extension there is no precedent for a linear instability with a non-trivial in-plane growth mode \cite{lagnado1985stability}. In a separate study, the authors proposed a coil-stretch instability \cite{nafar2021theory}, but this explanation was not accompanied by linear stability analysis or nonlinear simulations to explain the cross-hatch pattern. Second, predictions did not lend themselves to experimental validation: the instability develops on microscopic scales in a material with no obvious contrast marker for scattering methods.  Without a corroborating prediction or explanation from a continuum model, it is difficult to know whether the CMS predictions are primarily connected to real physics or some non-trivial detail of the NEMD simulation environment (e.g. boundary conditions or finite size effects). 

While the CMS predictions are surprising as a whole, there are partial corollaries across several other polymer flow instabilities. First, the CMS simulations show spatially correlated variations in polymer configuration at microscopic scales: this is a common feature in shear banding and shear induced demixing instabilities \cite{boudaghi2023microstructural,saito2003phase,fielding2003early,peterson2016shear,lewy2025elastic}. Second, CMS simulations show strong spatial localization of chain stretching, which may be a typical feature of so-called elastic turbulence across many entangled polymer models \cite{lewy2025elastic,grillet2002stability}. Third, the variations in configuration are spatially organized along stable orientation angles despite the stretching/rotating effects of flow: this is known to occur in polymer solutions, where stress-enhanced concentration fluctuations precede shear induced demixing instabilities \cite{fredrickson1987fluctuation,hashimoto1992butterfly,milner1993dynamical,cromer2017concentration}. Similarly, the literature on ``transient shear banding'' shows that small variations in polymer configuration can be transiently amplified during startup even in the absence of a true linear instability \cite{adams2011transient}. 

In this letter, we will show that a subcritical flow instability in a standard entangled polymer model undergoing 2D planar extensional flow reproduces many relevant features of CMS. While the homogeneous base flow is linearly stable, small fluctuations in the initial configuration are amplified along a cross-hatch pattern with a cutoff lengthscale set by stress diffusion. The mechanism of amplification is explained in terms of the counter-rotation of plane waves and polymer orientation.  For sufficiently large initial perturbations, nonlinear simulations reveal a self-sustaining inhomogeneous flow with configurationally distinct domains loosely aligned to a cross-hatch pattern. The mechanism of the nonlinear instability is explained in terms of nonlinear interactions between transiently amplified plane waves.  From these results we conclude that the NEMD predictions of CMS by Sefiddashti et. al. may represent a subcritical viscoelastic flow instability with physical relevance to a broad class of entangled polymer materials.  

\section{Equations and Methods}\label{sec:Equations-and-Methods}

In this study, the viscoelastic properties of a monodisperse entangled linear polymer melt are represented via the Rolie-Poly (RP) model \cite{likhtman2003simple}. We include the regularized Ianniruberto-Marrucci correction \cite{ianniruberto2001simple,drucker2024definite,drucker2025study} to ensure thermodynamic consistency. The full nondimensionalized model equations are given by: 

\begin{equation} \overset{\nabla}{\cb}=-\cb+\db-6Z\left(1-\lambda^{-1}\right)\left(\cb+\beta \lambda^{-1}\left(\cb-\db\right)\right)+\epsilon\nabla^{2}\cb\label{eq:RP_start} \end{equation}

\begin{equation} 0=-\nabla p+\nabla\cdot\cb+\eta\nabla^{2}\ub\hspace{0.7cm}\nabla\cdot\ub=0 \end{equation}
with

\begin{equation}
\overset{\nabla}{\cb}=\frac{\partial\cb}{\partial t}+\ub\cdot\nabla\cb-\gradu^{T}\cdot\cb-\cb\cdot\gradu
\end{equation}
and

\begin{equation}
\lambda =\sqrt{\frac{\text{tr}\cb}{3}}\hspace{0.7cm}\beta=\beta_{0}\tanh\left(\Lambda Z(1-\lambda^{-1})\right).\label{eq:RP_end}
\end{equation}

In the above equations, time $t$ is scaled by the equilibrium relaxation time $\tau_{D}$, stress $\cb$ is scaled by the shear modulus $G$, position $\textbf{x}$ is scaled by the characteristic size of the simulation domain $H$, and velocity $\ub$ is scaled by $H/\tau_{D}$. We evaluate equations \ref{eq:RP_start} - \ref{eq:RP_end} in the plane of flow for 2D planar extension, assuming no variation in the vorticity direction. Nonlinear simulations employ Kraynik--Reinelt (KR) boundary conditions \cite{kraynik1992extensional}. The characteristic length $H$ is taken to be the square root of the area of the KR cell.  Linear stability calculations generalize to unbounded flow but may assume an implicit KR domain size $H$ for nondimensionalization.

The dimensionless numbers that govern this problem are as follows: $Z=\tau_{D}/3\tau_{R}$ is a proxy for the degree of entanglement, comparing the equilibrium timescales for orientation and stretch relaxation, $\beta_{0}$ controls the strength of convective constraint release (CCR), $\eta$ compares the solvent viscosity to the polymer viscosity, $\epsilon = D\tau_D/H^2$ controls the lengthscale of stress diffusion, and finally the Weissenberg number $\wi=\dot{\varepsilon}\tau_D$ compares the overall rate of deformation $\dot{\varepsilon}$ to the equilibrium rate of stress relaxation. Additional simulations were performed with finite extensibility (FE) corrections in place, however the chain stretch $\lambda$ was typically not very large, $\lambda < 2$, and therefore not significantly impacted by FE.  In the interest of maintaining a minimal parameter model, FE corrections have been excluded from this letter.

For linear stability analysis, the configuration tensor of the homogeneous base flow is perturbed by a plane wave perturbation of amplitude $A$, $\cb(t,\boldsymbol{x})=\cb_{0} + A\delta\cb(t)e^{i\kb\cdot\boldsymbol{x}}$. The plane waves are advected by flow such that $\partial_{t}\kb=-\gradu\cdot\kb$, and transient growth/decay is quantified in terms of changes in the streamfunction perturbation amplitude $\phi(t)$. The initial perturbation $\delta\cb_0=\delta\cb(t=0)$ is chosen to avoid fast initial transients related to chain retraction or elastic recoil: specifically, we choose $\delta \cb_0 = \kb_0\kb_0 - \kb_{0\perp}\kb_{0\perp}$ with $\kb_{0\perp}$ orthogonal to the initial wave vector $\kb_0$ in the plane of flow but identical in magnitude.  This initial perturbation to configuration ensures $\text{tr}\delta \cb_0=0$, avoiding chain retraction transients, and $\kb_{0\perp}\cdot\delta\cb_0\kb_0 = 0$, avoiding elastic recoil transients in the initial condition.

For nonlinear flow simulations, we employ a pseudospectral Fourier discretization in space with KR boundary conditions and a time stepper based on RK3 with Strang operator splitting. The initial condition is the homogeneous base flow $\cb(t,\textbf{x})=\cb_0$ plus random initial noise $A\Delta \cb(\textbf{x})$ where $A$ is the noise amplitude and $\Delta\cb$ is a noise function that is normalized by its maximum value and smoothed at the stress diffusion length $\epsilon^{1/2}$ via a Gaussian filter.

The nonlinear simulation results reported in this letter were performed with a grid size of $N=128$ and $1000$ time steps per KR period of Hencky strain $\varepsilon_H\approx0.962$, unless otherwise stated. Simulations were checked for spatial convergence ($N=32-256$), temporal convergence ($500-4000$ steps per period), system size consistency ($\epsilon =10^{-4} - 10^{-2}$), and consistency across two square KR lattices \cite{kraynik1992extensional}. Statistical analyses of unstable flows were validated for at least three initial noise seeds.

\section{Results: Linear Perturbations\label{sec:Linear-perturbations}}

\begin{figure}
    \centering
    \includegraphics[width=0.75\textwidth]{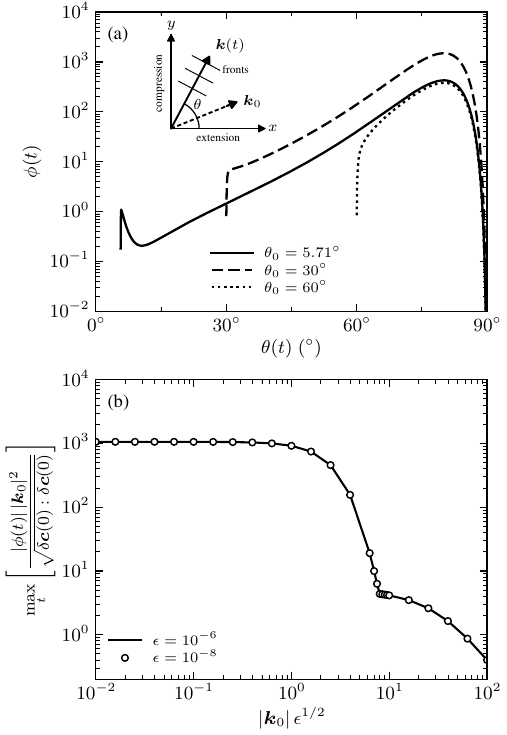}
    \caption{Linear response of steady planar extension to a
    single plane wave perturbation for the Rolie--Poly model
    at \(Z = 50\), \(\beta_0 = 4.5 \times 10^{-2}\), \(\wi = 10\), and
    \(\eta = 10^{-3}\).
    (a) Stream-function perturbation amplitude \(\phi(t)\) vs. the
    wavevector orientation \(\theta(t)\) for three different initial
    orientations, with \(\epsilon = 10^{-3}\) and \(|\kb_0| = 2\pi\).
    Time progresses from left to right along each curve.
    The inset shows \(\theta\) measured from the extensional axis
    to the wavevector \(\kb\), which is perpendicular to the wavefronts.
    (b) Maximum stream-function response \(\max_t|\phi|\)
    vs. the scaled initial wavenumber
    \(|\kb_0|\epsilon^{1/2}\) for \(\theta_0 = 30^\circ\),
    with \(\epsilon = 10^{-6}\) and \(10^{-8}\).}
    \label{fig:linear}
\end{figure}

In the NEMD simulations of Sefiddashti et al., CMS was reported for conditions around $Z=15$, $\wi=10$, and $\eta\ll1$. The appropriate value of $\beta_{0}$ is not directly known in the NEMD simulations; Sefiddashti et. al. suggest $\beta_{0}=4.5 \times 10^{-2}$ based on comparisons in steady shear flow \cite{boudaghi2023microstructural}, but larger values (up to $\beta_{0}=1$) have been used to modulate the presence or absence of shear banding instabilities \cite{likhtman2003simple,adams2008non,lewy2025elastic}. For comparison with the CMS observations, the RP simulations in this study focus on similar values of $\wi=10$, $\eta=10^{-3}$, $\beta =4.5 \times 10^{-2}$, and $Z = 50$. Unstable flows were found for lower values of $Z$ down to $Z = 25$, but the larger value of $Z = 50$ is chosen as a focus to emphasize the dynamics for a typical unstable flow rather than a marginally unstable flow.  

Starting from an initial plane wave perturbation, the wavevector $\kb$ rotates from its initial orientation \(\theta_0=\arctan(k_{y0}/k_{x0})\), measured relative to the extensional axis, toward the compressional axis. The wavefronts, which are perpendicular to the wavevector, likewise become increasingly aligned with the extensional axis (see the inset in  Fig.~\ref{fig:linear}(a)). Asymptotic linear stability is guaranteed at long times: wavevectors aligned to the axis of compression grow exponentially, and the stabilizing effects of stress diffusion become dominant.  

Fig.~\ref{fig:linear}(a) shows how the flow generated by the perturbation evolves as the wavevector rotates. Along each curve, time progresses from left to right. Each perturbation initially generates no flow, $\phi=0$, but as the wavevector rotates the streamfunction $\phi$ becomes significantly perturbed along the wavevector direction. For all three initial wavevector orientations, perturbation flow reaches its maximum at approximately \(\theta = 80^\circ\), corresponding to wavefronts inclined just \(10^\circ\) from the extensional axis. Among the initial orientations considered, the largest response was observed for \(\theta_0 = 30^\circ\).

To understand how transient amplification varies with the initial wavenumber of the perturbation, Fig.~\ref{fig:linear}(b) shows the maximum perturbation to streamfunction $\phi(t)$ normalized for both the $\kb\to0$ wavenumber dependence $\phi \sim \kb_0^{-2}$ and the initial perturbation amplitude $\delta c_0$ as a function of the scaled initial wavenumber $|\kb_0|\epsilon^{1/2}$. The results for \(\epsilon = 10^{-6}\) and \(10^{-8}\), both starting from \(\theta_0 = 30^\circ\),  collapse onto a single curve: perturbations are amplified for low wave numbers and suppressed on lengthscales smaller than stress diffusion.

Before proceeding to nonlinear flow results, we briefly summarize the essential mechanism of transient amplification.  First, the base flow features polymers that are highly aligned to the axis of extension.  The initial plane wave perturbation introduces an oscillating "tilt" normal to the wavevector axis: the oscillating tilt must align with the wavevector axis for momentum balance when the solvent viscosity is small $\eta\to0$.  In extensional flow, however, the polymer orientation and the wavevector rotate in opposite directions: to satisfy momentum balance, a Kolmogorov flow (KF) within the plane wave produces a shear flow that rotates the perturbative tilt back into alignment with the wavevector. When the wavevector is predominantly aligned to the axis of extension or compression, the counter-rotation and the KF are both slow.  For intermediate angles, faster counter-rotation requires faster KF flows leading to larger values of $\phi(t)$.  Within these intermediate angles, faster KF tend to arise for systems with higher entanglement $Z\gg1$, lower CCR $\beta_0\ll1$, and wavevectors that are more aligned to the axis of compression.  In such cases, the polymers in the base flow are more aligned to the axis of the KF and chain retraction is fast - tilt adjustments require flows that are strong enough to engage chain stretching effects at the perturbative scale, and the amplification to $\phi(t)$ is very large as a result.

\section{Results: Nonlinear Simulations}\label{sec:Nonlinear-simulations}

We focus our discussion on nonlinear Rolie-Poly simulations using $Z=50,\beta_{0}=4.5 \times 10^{-2},\epsilon=10^{-3},\eta=10^{-3}$ with $\wi=10$, using a grid of $N=128$.

For small initial perturbation amplitudes, $A < A_c$, where $A_c$ is the critical amplitude exceeded to trigger nonlinear instabilities, simulations show a transient gain, $\Gamma$, that peaks at a Hencky strain around $\varepsilon_H\approx1$ and subsequently decays, consistent with the predictions from the linear stability analysis.  For larger initial perturbations, $A>A_c$, the initial perturbation grows to become a self-sustaining process with properties independent of the initial noise signal.

\begin{figure}
    \centering
    \includegraphics[width=0.4\linewidth]{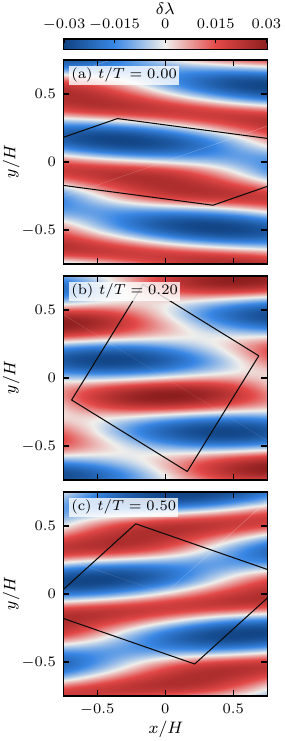}
    \caption{Heatmap of the chain-stretch fluctuation against the volume-averaged chain stretch $\delta \lambda=\lambda-\bar{\lambda}$ at $t/T=0,0.2,0.5$ at the exact edge state for $Z=50,\wi=10$ perturbed at the critical amplitude of $A_c=1.33\times10^{-2}$. Here, $T$ is the Kraynik-Reinelt period corresponding to a Hencky strain of $\varepsilon_H\approx0.962$. The superimposed parallelograms are the deforming simulation cells.}
    \label{fig:edge-frames}
\end{figure}

At the critical amplitude, $A=A_c$, we observe a metastable periodic self-sustaining process: the flow appears to contain two dominant plane waves, with wavevectors aligned to $\theta_{1,0} > 0$ and $\theta_{2,0} < 0$ with $\theta_1 > -\theta_2$.  The first plane wave is initially dominant, but just before it rotates into collapse the second plane wave grows and disrupts the first one: the stretched sections of the two plane waves rotate to align in a direction $\theta_{2}=-\theta_{1,0}$ while the nonlinear interactions seed a new plane wave with orientation $\theta_{1}=-\theta_{2,0}$.  This sequence is shown in Fig. \ref{fig:edge-frames} for reference. The size of the features and the duration of the period are matched to the KR box size and remapping time, respectively; this edge state is likely not the absolute minimum perturbation for instability in an unbounded extensional flow. 

Where unstable flow conditions exist, the critical perturbation amplitude $A_c$ appears to have a predictable scaling based on the maximum amplification of the streamfunction, $\Gamma_\text{max}$, from the linear stability analysis c.f. Fig. \ref{fig:linear}.  If the initial growth from amplitude $A_c$ to amplitude $\Gamma_{\text{max}}A_c$ is predicted by linear stability, the nonlinear effects of order $(\Gamma_{\text{max}}A_c)^2$ must be sufficient to re-seed plane wave perturbations at lower orientation angles, $(\Gamma_{\text{max}}A_c)^2 \sim A_c$.  This suggests an approximate scaling $A_c \sim 1/\Gamma_{\text{max}}^2$.  This scaling argument shows good agreement with estimates of $A_c$ across a wide range of conditions. At $Z=50$, we find the maximum amplification $\Gamma_\text{max}$ and critical perturbation amplitude $A_c$ occur for strain rates around $\wi\approx3$.  

\begin{figure}
\centering
    \includegraphics{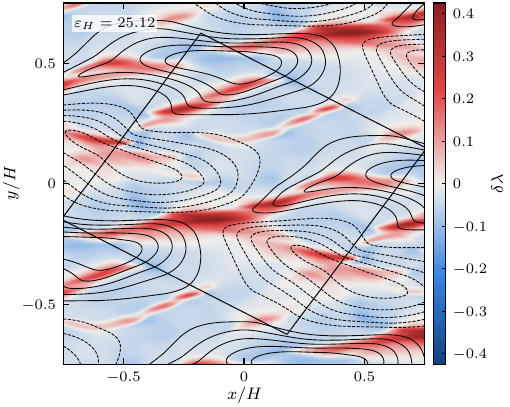}
    \caption{\label{fig:heatmap}Heatmap of the deviation of chain stretch compared to the volume-averaged stretch, $\delta \lambda=\lambda-\bar{\lambda}$, with contours of the perturbation streamfunction overlaid (solid lines for counter-clockwise vorticity, dashed lines for clockwise). The solid parallelogram corresponds to the deforming periodic Kraynik-Reinelt cell. Here a strongly stretched region forms close to the origin due to a local extensional flow.}
\end{figure}

\begin{figure}
    \centering
    \includegraphics{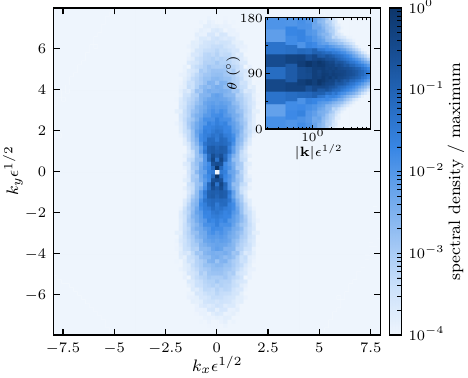}
    \caption{\label{fig:fourier}Time-averaged power spectrum of the chain-stretch fluctuation, $\delta \lambda$, in the steady unstable state averaged after the initial transient and pooled over five seeds. Main panel: spectral density in ($k_{x}\epsilon^{1/2},k_{y}\epsilon^{1/2})$. Inset: the same spectrum against $|\textbf{k}|\epsilon^{1/2}$ and angle $\theta$ of $\textbf{k}$ from the extension axis. The spectrum is concentrated at $\theta\approx 90\pm 15^\circ$, with large scale structures preferentially tilted $\pm15^\circ$ from the extensional axis and small scale structures smoothly decaying to $90^\circ$ along the extensional axis.}
\end{figure}

Above the critical amplitude, $A > A_c$, self-sustaining structures develop within a few units of Hencky strain. Individual patterns tend to decorrelate within $0.1-0.4$ strain units, but the spatial orientation and distribution of configurational variations is statistically steady when averaged across many units of strain.  Importantly, features of the saturated state do not appear to coarsen: the Fourier spectrum of the polymer configuration is statistically stationary after a few units of Hencky strain. Figures \ref{fig:heatmap} and \ref{fig:fourier} demonstrate simulation results from an initial noise amplitude $A=0.1$, though subcritical instabilities were observed for this parameter set down to amplitudes of around $A_c \approx 1.4\times10^{-2}$.

Fig. \ref{fig:heatmap} superimposes deviations in polymer stretch against deviations from planar extension in the streamfunction.  Changes in the streamfunction show rotation-dominated sections (closed loops) with strain-dominated sections at the junctions between rotating sections.  In the strain-dominated sections, the local strain rate exceeds that of the stable base flow by around an order of magnitude.  The vortices translate, rotate, and collapse to become predominantly shearing, which spreads and moderately dampens the high stretch domains. The residual higher-stretch domains may be re-amplified in localized extensional regions, and the cycle continues.


While the unstable flow is, on average, planar extension (flow type parameter $\xi=(|\mathbf{D}|-|\mathbf{\Omega}|)/(|\mathbf{D}|+|\mathbf{\Omega}|) = 1$, with $\mathbf{D}$ and $\mathbf{\Omega}$ as the rate of deformation and rotation tensors respectively), the instantaneous velocity field appears to have a spatially averaged flow type that is closer to shear flow, $\xi = 0.1$, with deformation localized along bands of high shear offset from the extensional axis.  In other words, on microscopic scales the polymer appears to produce the net planar extensional flow by shearing in alternating directions along slip planes that are transiently created and destroyed by the flow.

Fig. \ref{fig:fourier} displays the Fourier space structure of chain stretch taken as the equally-weighted average over many strain units after the initial transient and across several simulations. Strong signals for large scale structures, low $|\textbf{k}|\epsilon^{1/2}$, are observed near the origin of the main plot, with the preferred wavevector orientations of $75^\circ$ and $105^\circ$ corresponding to the angles of the arms of the X shape and as darker bands in the inset. We note these orientations are similar to the maximally amplified wavevector orientations from the linear stability analyses. Both preferred orientations occur to equal extents, as expected given the symmetry of the imposed flow. For high wavenumbers, $|\textbf{k}|\epsilon^{1/2} > 1$, features dissipate by stress diffusion, but higher wavenumber features are expected in the axis of compression. The characteristic feature width, or equivalently, the smallest scale of persistent structures, was calculated using the cutoff length 

\begin{equation}
\ell_{c}=\left(\frac{\left\langle q^{2}\right\rangle }{\left\langle q^{4}\right\rangle }\right)^{1/2},\quad q=\hat{\textbf{e}}_{\perp}\cdot\textbf{k},
\end{equation}

where $\langle\cdot\rangle$ denotes an average over Fourier modes weighted by their share of the variance of stretch deviation, $\delta \lambda$, and $\hat{\textbf{e}}_{\perp}$ is the unit normal with orientation angle $\approx75^\circ$ matching the preferred orientation angle in Fig. \ref{fig:fourier}. We find that for $10^{-4}\leq\epsilon\leq10^{-2}$ , the smallest large-scale features are independent of the system size, and for fixed bulk rheological properties and strain rate, $\ell_{c}\sim\epsilon^{1/2}$. If variations in chain stretch correlate to measurable changes in packing density, it is possible that X-ray scattering experiments could produce a similar scattering pattern to the one shown in Fig. \ref{fig:fourier}.  

At lower entanglement numbers $Z < 50$, larger initial perturbations are needed but fast initial transients related to stretch relaxation and elastic recoil can trigger numerical instabilities.  To check for the existence of unstable flows at $Z < 50$, we therefore employed a continuation method holding fixed $\eta = 10^{-3}$, $\beta_0 = 4.5 \times 10^{-2}$, and $\wi = 10$.  Starting from a fully developed $Z=50$ unstable flow, successive reductions in both the entanglement number $Z$ and the stress diffusion parameter $\epsilon$ were applied after approximately five units of Hencky strain.  With decreasing $Z$, variations in configuration became larger in scale and increasingly aligned along the axis of extension.  Unstable flows at $\wi=10$ were observed down to $Z=25$ but not found for $Z=20$ in our tests. By comparison, the NEMD simulations show CMS with a minimum entanglement number of $Z=13$.  For larger values of $\beta_0$, up to at least $\beta_0 = 1$, instabilities are still possible but require higher entanglement numbers to observe.

\section{Summary and Conclusions}

In this letter, we have shown that finite amplitude perturbations in planar extension lead to unstable flows in which polymers segregate into microscopic domains with distinct configurations, with flow-induced structures predominantly oriented off the axis of extension.  We connect the instability mechanism to transient amplification of plane waves and their nonlinear interactions.  To the best of our knowledge, this is the first continuum flow instability prediction for unbounded 2D planar extension in any single-phase system.

The flow instability that we observe bears qualitative similarities and quantitative differences to earlier NEMD observations of a ``configurational microphase separation'' (CMS).  Similarities include regions of enhanced chain stretch aligned at stable angles relative to the flow direction, and differences include lower levels of chain stretching and higher levels of entanglement needed to observe the instability. The qualitative similarities strongly imply a close connection, and quantitative differences may be explained by inherent limitations of the RP model as a descriptor of entangled polymer rheology in strong extensional flow conditions $\wi\sim Z$.  This seems particularly true given the disentangled state of stretched polymers in the NEMD simulations, as RP does not resolve entanglement dynamics at this level.

Nonetheless, it is not yet clear whether the term CMS is an appropriate description for the flow instability that we have observed, or indeed what should constitute a configurational phase in the first place; for example it is not clear whether shear banding instabilities should be included under the CMS umbrella.  In any future studies of CMS related phenomena, it may be worth revisiting theoretical predictions of shear banding instabilities in continuum models with physically realistic values for stress diffusion $\epsilon$ and flow curvature to understand how configurational variations are likely to manifest on both microscopic and macroscopic lengthscales \cite{boudaghi2023microstructural}.

Finally, our simulation results point to the need for increased attention to experimental validation.  If changes in polymer configuration lead to spatial variations in the polymer packing density, such variations may be detectable by X-ray scattering.  For a stronger and more predictable scattering signature, this flow instability may also appear in mixtures where configurational and compositional segregation correlate \cite{tourani2026coil,cromer2017concentration}. Overall, opportunities for experimental validation certainly exist but may require expanded efforts to understand how this instability manifests in systems that allow more natural contrast markers for scattering methods.

\bibliography{references}

\end{document}